\newcommand{\titlelc}{List Comprehension}
\documentclass[
]{ceurart}

\usepackage{listings}
\renewcommand{\titlelc}{\texttt{List Comprehension}}

\usepackage{algorithmic}
\usepackage{graphicx}
\usepackage{textcomp}
\usepackage{xcolor}
\usepackage{graphicx}
\usepackage{booktabs}
\usepackage{url}
\usepackage[table]{xcolor}
\usepackage{colortbl}
\usepackage[font=normalsize]{caption}
\usepackage{tcolorbox}
\tcbuselibrary{listings, skins}
\usepackage{caption}
\usepackage{subcaption}
\usepackage{float} %
\usepackage{placeins}
\usepackage{bbding}
\usepackage{multirow}
\usepackage[normalem]{ulem} %

\lstdefinestyle{mypython}{
    language=Python,
    keywordstyle=\color{magenta},
    commentstyle=\color{green!60!black},
    stringstyle=\color{orange},
    basicstyle=\ttfamily\footnotesize,
    stepnumber=1,
    showstringspaces=false,
    tabsize=4,
    breaklines=true
}

\usepackage{xcolor}

\begin{document}
\conference{Preprint.}
\makeatletter\def\@copyrightLine{}\makeatother

\title{LLM Refactoring for Pythonic Code:
The Case of \titlelc}

\author[1]{Nanthit Temkulkiat}
\author[2]{Olivier Nourry}
\author[3]{Chaiyong Ragkhitwetsagul}[%
email=chaiyong@cp.eng.chula.ac.th,
]
\cormark[1]
\author[1]{Morakot Choetkiertikul}
\author[2]{Raula Gaikovina Kula}
\author[2]{Yoshiki Higo}

\address[1]{Faculty of Information and Communication Technology, Mahidol University, Thailand}
\address[2]{The University of Osaka, Japan}
\address[3]{Department of Computer Engineering, Faculty of Engineering, Chulalongkorn University, Thailand}

\cortext[1]{Corresponding author.}

\begin{abstract}
Recent advances in Generative AI (GenAI) technologies, such as Large Language Models (LLMs), have greatly improved automated code refactoring, offering the potential to refactor non-idiomatic Python code into more concise and readable forms. In the Python community, writing ``Pythonic'' code (i.e., code that follows idiomatic patterns such as list comprehensions) is a widely accepted convention that emphasizes clarity and conciseness. Leveraging ChatGPT helps developers reduce the manual effort for code writing, but it is unknown how well it can properly implement idiomatic code.

This study presents early results from a qualitative exploration of how effectively ChatGPT (GPT-4o) can refactor non-Pythonic code into idiomatic Python, with a particular focus on idiomatic list comprehensions.
Our results show that ChatGPT is highly consistent and largely correct in applying list comprehensions, and it always grounds its explanations in the specific code elements it changes.
However, our manual analysis reveals a more surprising gap: in 60\% of the files, ChatGPT's explanation never connects the refactoring to a higher-level rationale such as readability, performance, or maintainability, meaning the model can consistently perform a correct idiomatic transformation without ever articulating why it matters.
This disconnect between correct action and articulated intent, rather than the refactoring accuracy itself, is the central finding of this early-results study, and it motivates a research agenda with six research questions to outline future research directions on improving the explainability of GenAI-driven refactoring.
As GenAI technologies become more intertwined with developer workflows, understanding how to evaluate generated idiomatic refactoring will be key to quality AI-assisted software evolution.
\end{abstract}


\maketitle

\section{Introduction}
\label{1_introduction}

In the Python community, writing “Pythonic’’ code, idiomatic patterns valued for clarity, expressiveness, and consistency, is a widely encouraged convention (Section~\ref{2_background}) that also brings measurable benefits: idioms such as list comprehensions have been shown to reduce memory usage and execution time relative to equivalent loop-based code~\cite{Leelaprute2022}. Yet developers, especially beginners or those transitioning from other languages, frequently produce non-idiomatic code, motivating research into automated refactoring tools that align code with community best practices~\cite{Zhang_2024}.

\begin{figure}[htb]
  \centering
  \begin{subfigure}[b]{0.49\linewidth}
    \begin{lstlisting}[style=mypython, basicstyle=\ttfamily\scriptsize]
indexes = gmm.means_.astype(int).tolist()
new_indexes = []
for [y, x] in indexes:
    new_indexes.append((y - padding, x - padding))
    \end{lstlisting}
    \caption{Original}
    \label{fig:code_comparison_original}
  \end{subfigure}\hfill
  \begin{subfigure}[b]{0.49\linewidth}
    \begin{lstlisting}[style=mypython, basicstyle=\ttfamily\scriptsize]
new_indexes = [(int(y - padding), int(x - padding))
                for y, x in gmm.means_]
    \end{lstlisting}
    \caption{Refactored (using a list comprehension)}
    \label{fig:code_comparison_refactored}
  \end{subfigure}
  \caption{Original and GenAI refactored code with \texttt{list comprehension}}
  \label{fig:code_comparison}
\end{figure}

Figure~\ref{fig:code_comparison} shows a motivating example: a two-line \texttt{for} loop rewritten as a single list comprehension, a common Pythonic idiom that builds lists with concise, declarative syntax.

\begin{figure*}[]
    \centering
    \includegraphics[width=\textwidth]{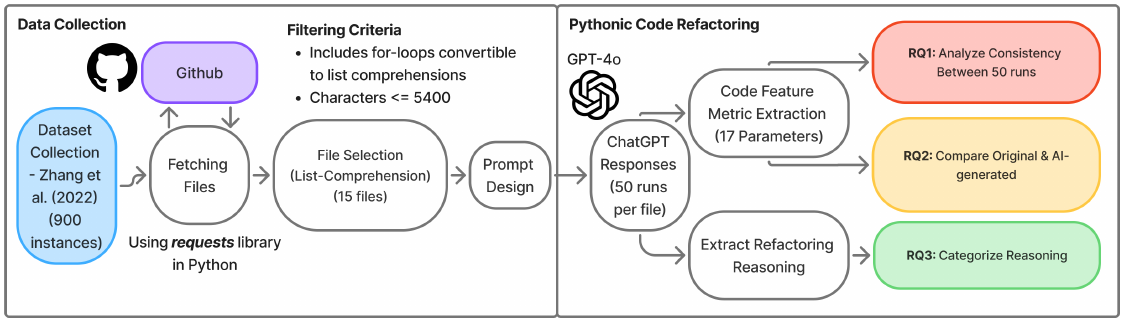}
    \caption{Overview of Research Methodology}
    \label{fig:overview}
\end{figure*}

Most closely related, Midolo and Di Penta~\cite{Midolo2025GPTRefactoring} recently showed at scale that GPT-4 refactors non-idiomatic Python effectively (Section~\ref{2_background}). This establishes \emph{that} GPT-4 refactors effectively at scale, not \emph{how}: it leaves open whether that behavior is consistent across repeated generations, what structural changes each refactoring induces, and whether the model's explanations articulate genuine intent, the three gaps this paper targets.

In this study, we address this gap by empirically characterizing \emph{how} ChatGPT (GPT-4o) refactors non-Pythonic code into idiomatic list comprehensions, its behavioral consistency, structural footprint, and reasoning quality, rather than simply whether it can produce a Pythonic result. We ask three research questions:

\textit{\textbf{RQ1}: What proportion of generated refactorings involves the use of list comprehension?} This RQ measures not just whether ChatGPT can apply the idiom, but how consistently it does so across 50 repeated generations of an identical prompt.

\textit{\textbf{RQ2}: How does GenAI refactored code differ from the original code in terms of code structure and measurable metrics?} This RQ quantifies the refactoring's structural footprint across 17 code metrics, beyond the mere presence of a list comprehension.

\textit{\textbf{RQ3}: Does GenAI reasoning reference specific code elements and explain the intent behind the refactorings?} This RQ tests whether ChatGPT explains \emph{why} a change matters, not just \emph{what} it changed, the distinction a developer needs to decide whether to accept a refactoring.

To investigate these questions, we used 15 files targeting list comprehensions from a 900-instance dataset of non-idiomatic Python code~\cite{zhang2022makingpythoncodeidiomatic}, prompted ChatGPT to refactor each multiple times, and analyzed the outputs by comparing code features, measuring statistical differences, and evaluating explanation quality.

Our results confirm that ChatGPT is highly consistent and largely correct: it reliably introduces list comprehensions and always grounds its explanations in specific code elements. The more consequential finding is what these explanations leave out: in 60\% of the files, ChatGPT's reasoning never rises above describing \emph{what} changed to articulate \emph{why} it matters, performing correct transformations without communicating the intent a developer needs to trust or learn from them. This gap between reliable action and articulated understanding, rather than refactoring accuracy alone, motivates the research agenda we outline in this paper.

\section{Background and Related Work}
\label{2_background}

\subsection{Pythonic Idioms and List Comprehensions}
\label{2_background:idioms}

``Pythonic'' code refers to programs written in the idiomatic style favored by the Python community, rooted in the \emph{Zen of Python}~\cite{PEP20}, a set of guiding aphorisms (e.g., ``simple is better than complex,'' ``readability counts''). Alexandru et al.~\cite{Alexandru2018} and Farooq and Zaytsev~\cite{Farooq2021} both showed empirically that being Pythonic is not reducible to a fixed rule set: developers apply it as a shared, context-dependent convention rather than a checklist, motivating empirical rather than purely rule-based studies of idiomatic refactoring such as ours.

List comprehensions are among the most recognizable Pythonic idioms: a declarative replacement for a \texttt{for}-loop that builds a list (Figure~\ref{fig:code_comparison}), shown to reduce memory usage and execution time relative to loop-based code~\cite{Leelaprute2022}.

\subsection{Adoption and Automated Refactoring of Pythonic Idioms}
\label{2_background:refactoring}

Existing studies have explored both the adoption and automation of Pythonic idioms. Sakulniwat et al.~\cite{Sakulniwat2019} found, in a case study of the \texttt{with open} idiom across four projects, that developers adopt idiomatic forms over time, while Leelaprute et al.~\cite{Leelaprute2022} measured the memory and execution-time differences of nine idioms and Zhang et al.~\cite{ZhangZejun2023} traced such performance differences to code features at corpus scale. To automate such improvements, Zhang et al.~\cite{10172780} introduced \textsc{RIdiom}, a rule-based system later extended to compare rule-based, LLM-based, and hybrid approaches~\cite{Zhang_2024}; these systems achieved high precision and recall but focused on correctness and benchmark accuracy rather than the consistency or reasoning quality of LLM-generated refactorings.

More recently, Midolo and Di Penta~\cite{Midolo2025GPTRefactoring} showed at scale, across a benchmark of over 1{,}000 methods spanning 12 idioms, that GPT-4 frequently outperforms rule-based approaches such as \textsc{RIdiom} in refactoring coverage and correctness. As discussed in Section~\ref{1_introduction}, this benchmark-style evaluation leaves open \emph{how} such refactorings are produced, the gap our study targets by examining ChatGPT's refactoring \emph{behavior} in depth.

\subsection{Code Metrics for Refactoring Analysis}
\label{2_background:metrics}

To assess structural change beyond the binary presence of a list comprehension (Table~\ref{tab:metrics}), we extract 17 syntactic metrics from the AST. Our line-length, comment, conditional, loop, and assignment counts follow the local code features that Buse and Weimer~\cite{Buse2010} associate with human readability judgments, several of which Zhang et~al.~\cite{ZhangZejun2023} also vary when studying the performance of Python idioms. The remaining size, modularity, and comprehension counts are direct AST measures, the last operationalizing the idiom under study. Readability is additionally approximated with the Gunning Fog index~\cite{Gunning1952}, a prose formula applied to the source text rather than a validated code-readability measure, consistent with the premise that Pythonic idioms are valued in part for their effect on human readability~\cite{Alexandru2018}.

\subsection{LLM-Generated Code Explanations}
\label{2_background:explanations}

Large language models are increasingly used not only to generate or transform code, but to explain the reasoning behind their suggestions~\cite{Fan2023}. Kabir et al.~\cite{Kabir2024} found that 52\% of ChatGPT's answers to programming questions contain incorrect information, yet participants preferred them 35\% of the time for their comprehensiveness and articulate style and overlooked the errors in 39\% of cases, while Akram et al.~\cite{10.1145/3715753} showed that automatically enriching prompt context raises method-name generation accuracy by 12--17\% relative exact match across five different LLMs, indicating that how a task is framed can matter as much as which model performs it. Together, this suggests that an LLM's ability to perform a code transformation correctly does not guarantee it can explain \emph{why} the transformation is beneficial, the gap RQ3 investigates for idiomatic refactoring specifically.

\section{Methodology}
\label{3_methodology}

Figure~\ref{fig:overview} overviews our study pipeline: data collection and filtering, AI-refactored code generation, and metric analysis to answer each RQ, detailed below.

\subsection{Data Generation}
We used the manually reviewed dataset of Zhang et~al.~\cite{zhang2022makingpythoncodeidiomatic}, obtained from their replication package\footnote{https://doi.org/10.5281/zenodo.6367738}, which contains 900 refactoring instances spanning nine Pythonic idioms (100 per idiom). From its 100 list-comprehension instances we retrieved the corresponding source files from GitHub, of which 75 remained resolvable, and selected the 15 under 5,400 characters, a length chosen for prompt-based evaluation while keeping the sample manageable for in-depth analysis. These programs come from real-world open-source projects (preprocessing, testing, model evaluation), covering diverse contexts such as simple and nested loops.

\begin{table}[tb]
\centering
\caption{Extracted Code-Level Metrics}
\label{tab:metrics}
\begin{tabular}{ll}
\toprule
\textbf{Metric} & \textbf{Description} \\
\midrule
chars, lines & Character count and code length \\ 
loops, ifs, assigns & Control and assignment structures \\
list\_comps, dict/set\_comps & Idiomatic comprehension usage \\
functions, classes & Code modularity indicators \\
comments, gunning\_fog & Readability features \\
others & Augmented assignments, ternaries, etc. \\
\bottomrule
\end{tabular}
\end{table}

\paragraph{Prompt Design}
Each program was refactored with GPT-4o through the OpenAI API rather than the ChatGPT web interface (\texttt{gpt-4o}, \texttt{temperature}~=~0, \texttt{max\_completion\_tokens}~=~2048), using a two-part prompt whose components follow the categorization of developer-written prompts by Tafreshipour et~al.~\cite{tafreshipour2025promptingwildempiricalstudy}. The \textit{system message} carries the \emph{Role} (a Python code reviewer), the \emph{Directive} (refactor non-Pythonic code into Pythonic code), and the \emph{Output Instruction}: a two-section response giving the refactored code, then reasoning structured into (1) an explanation of the refactoring, (2) the Pythonic idioms used, and (3) their effect on behavior, performance, readability, or semantics. The \textit{user message} restates the directive, adds the \emph{Consideration} that both sections must be present, and supplies the source code. Each file was submitted 50 times with identical prompts; because decoding is greedy at \texttt{temperature}~=~0, the variation reported in Section~\ref{4_results} reflects residual model nondeterminism rather than sampling diversity. prompts are available in our replication package\footnote{https://github.com/EarnGH/Idiomatic-Refactoring}.

\subsection{Answering RQs}
After collecting all outputs, we analyzed the refactorings quantitatively and qualitatively to answer the RQs. 

To answer RQ1, we analyzed the consistency and correctness of idiomatic usage. For each of the 50 generations per file, we parsed an abstract syntax tree (AST) before and after refactoring and counted list comprehensions; an increase indicated a new idiomatic transformation. We also manually verified the functional correctness of each transformation, with two annotators (the first author and another author) comparing evaluations and calculating inter-rater agreement using Cohen’s Kappa.

To answer RQ2, we extracted 17 syntactic metrics (Table~\ref{tab:metrics}) from both original and refactored code, including line count, number of loops, assignments, comprehensions, and readability index. 
These metrics enabled a statistical comparison of structural changes using the nonparametric Wilcoxon signed-rank test.

To answer RQ3, we manually analyzed the model's reasoning for the initial refactoring generation of each file. Two annotators (two of the authors) independently labeled whether each explanation (1) referenced concrete code elements and (2) connected abstract intents, such as readability or performance, to those elements, achieving complete agreement (Cohen’s Kappa = 1.0). These annotations were used to evaluate the clarity and depth of ChatGPT’s reasoning (Section~\ref{4_results}).

\section{Study Results}
\label{4_results}

\subsection{Idiomatic Usage and Manual Correctness Check}

We find that 10 out of 15 files (66.7\%) showed an increase in all 50 runs. In contrast, 3 files (20\%) showed no increase, and 2 files (13.3\%) exhibited partial increases, with some runs successfully refactoring loops into list comprehensions and others not.
Note that when a refactoring adds and deletes the same number of list comprehensions, the automated check would not detect it as an increase in list comprehension usage.

To complement automated counting, two authors manually verified correctness by reading and reasoning about the code rather than executing it (Section~\ref{sec:threats}), finding that 13 out of 15 files (87\%) contained list comprehensions that were syntactically valid and, to the best of their judgment, functionally equivalent to the original loop-based code.

Of the two cases judged incorrect, one used a \texttt{for} loop to build a list from a numeric range, which ChatGPT correctly replaced with \texttt{list(range(...))}, Pythonic but not a list comprehension; the other left the original loop structure unmodified. This confirms that ChatGPT frequently applies Pythonic idioms and, under manual inspection (not execution or tests), produces syntactically valid, functionally equivalent transformations in most cases.

\textbf{To answer RQ1, 66.7\% of the 15 files refactored by ChatGPT consistently showed increased list comprehension usage, and 87\% of the 15 files were manually verified, through code inspection rather than execution, to use syntactically valid and functionally equivalent list comprehension syntax.}

\subsection{Metrics Comparison}

\begin{table*}[tb]

\caption{Comparison of the original vs AI-generated Code metrics with a statistical test. The numbers shown are the mean values over 50 runs. 
\textcolor{green!50!black}{Green}, \textcolor{red!75!black}{red}, and \textcolor{yellow!60!black}{yellow} rows indicate metrics that increased, decreased, and no-change after refactoring. 
* denote levels of statistical significance (* for $p < 0.05$, ** for $p < 0.01$, and *** for $p < 0.001$).}

\label{tab:rq2}
\centering
\begin{tabular}{clrrrrr}
\toprule
\textbf{No.} & \textbf{Metric} & \multicolumn{2}{c}{\textbf{Original}}  & \multicolumn{2}{c}{\textbf{AI-generated}} & \textbf{p-value} \\
\cmidrule{3-4}\cmidrule{5-6}
& & Mean & SD & Mean & SD & \\
\midrule
\rowcolor{red!10} 1 & chars & 3714.20 & 1063.8809 & 2663.88 & 792.8655 & 0.000122*** \\
\rowcolor{red!10} 2 & \textcolor{red}{$\triangleright$} \uline{\textbf{lines}} & \uline{\textbf{113.27}} & \uline{\textbf{29.9129}} & \uline{\textbf{80.58}} & \uline{\textbf{22.1566}} & \uline{\textbf{0.000061***}} \\
\rowcolor{green!10} 3 & avg\_line\_length & 33.08 & 6.2639 & 33.15 & 3.9113 & 0.803955 \\
\rowcolor{red!10} 4 & comments & 12.40 & 18.5041 & 1.13 & 1.8096 & 0.002218** \\
\rowcolor{green!10} 5 & functions & 5.53 & 3.1137 & 5.74 & 3.0934 & 0.833434 \\
\rowcolor{yellow!10} 6 & classes & 0.93 & 1.0328 & 0.93 & 1.0328 & - \\
\rowcolor{red!10} 7 & ifs & 5.40 & 4.3883 & 3.95 & 2.8121 & 0.010935* \\
\rowcolor{red!10} 8 & \textcolor{red}{$\triangleright$} \uline{\textbf{loops}} & \uline{\textbf{3.20}} & \uline{\textbf{1.1464}} & \uline{\textbf{1.57}} & \uline{\textbf{0.9771}} & \uline{\textbf{0.000859***}} \\
\rowcolor{red!10} 9 & imports & 6.33 & 4.3205 & 5.67 & 3.6315 & 0.201960 \\
\rowcolor{red!10} 10 & assigns & 21.67 & 13.0803 & 17.47 & 10.9069 & 0.001160** \\
\rowcolor{red!10} 11 & aug\_assigns & 0.60 & 0.7368 & 0.42 & 0.4908 & 0.243615 \\
\rowcolor{green!10} 12 & \textcolor{red}{$\triangleright$} \uline{\textbf{list\_comps}} & \uline{\textbf{0.40}} & \uline{\textbf{0.7368}} & \uline{\textbf{1.35}} & \uline{\textbf{0.9762}} & \uline{\textbf{0.002015**}} \\
\rowcolor{green!10} 13 & dict\_comps & 0.07 & 0.2582 & 0.13 & 0.3519 & 0.317311 \\
\rowcolor{green!10} 14 & set\_comps & 0.00 & 0.0000 & 0.13 & 0.3381 & 0.179712 \\
\rowcolor{yellow!10} 15 & lambdas & 0.07 & 0.2582 & 0.07 & 0.2582 & - \\
\rowcolor{green!10} 16 & ternaries & 0.47 & 0.7432 & 1.15 & 1.3056 & 0.021483* \\
\rowcolor{green!10} 17 & gunning\_fog & 13.58 & 2.7319 & 14.28 & 4.1097 & 0.302795 \\
\bottomrule
\end{tabular}
\end{table*}

To assess structural changes introduced by the model, we compared 17 code metrics between the original and AI-refactored versions. For each file, we average the code metric values across the 50 generations. We then applied a  Wilcoxon signed-rank test to the resulting 15 paired values (1 for each file) after confirming with a Shapiro-Wilk test that the data was not normally distributed.

Eight out of the 17 metrics exhibited statistically significant differences after refactoring, as shown in Table~\ref{tab:rq2}: \texttt{chars}, \texttt{lines}, \texttt{comments}, \texttt{ifs}, \texttt{loops}, \texttt{assigns}, \texttt{list\_comps}, and \texttt{ternaries}. Among these, three metrics, namely line count, number of \texttt{for}-loops, and number of list comprehensions, are directly related to the list comprehension idiom: line count and loop count had a \emph{p-value} lower than 0.001, and list comprehension count had a \emph{p-value} lower than 0.01.

The comment count also dropped sharply (12.40 to 1.13 on average): the model frequently deleted comments documenting the loops it replaced. This is an undesirable side effect for developers who expect a targeted transformation, and it also removes most of the natural-language text on which the Gunning Fog index operates.

\textbf{To answer RQ2, the generated code differs from the original code on eight of the 17 code metrics we studied, three of which are directly linked to the use of list comprehensions.}

\subsection{Analysis of the GenAI Reasoning}

We find that 6 out of 15 files (40\%) included explanations that connected abstract behavioral intent 
(e.g., readability, performance, semantics) back to specific code. For instance, in \texttt{color\_msvc.py}, 
the model stated: \textit{``Readability: The code is now more readable due to the use of f-strings and 
list comprehensions.''} Such examples show that while ChatGPT consistently identifies \emph{what} it changed, 
it is less consistent in explaining \emph{why} those changes matter.

\textbf{To answer RQ3, ChatGPT correctly references specific code elements (100\%), but when explaining refactoring changes, 40\% of the responses include abstract reasons that are too generic and ad hoc.}

\section{Research Agenda}
\label{5_discussion}

In this initial study, we investigated how ChatGPT refactors non-Pythonic code into idiomatic list comprehensions by analyzing 15 Python files across 50 refactoring generations. Our results show that ChatGPT consistently performs the expected transformations, with statistically significant improvements, but lacks concrete reasoning. Below, we formulate these as explicit \emph{future} research questions, distinguished from our study's RQ1--RQ3 (Section~\ref{1_introduction}) with an ``F'' prefix, and outline corresponding empirical methods:

\subsection{Enhancing the Reasoning with Context}

Since our RQ3 shows the reasoning generated is often abstract, our first research agenda asks how to enhance it:

\textbf{FRQ1} Which prompt‑engineering strategies and context most effectively elicit high‑level explanations (readability, maintainability, performance) from LLMs during refactoring?

\textbf{FRQ2} Can fine‑tuning an LLM improve the quality and relevance of its explanatory text, as measured by expert developer ratings?

Answering these may require agentic approaches that use broader context and tests, rather than an LLM alone, to explain a refactoring's benefits.

\subsection{Expanding the Idiomatic Examples Across Different GenAI Technologies}

Our second research agenda extends the study beyond ChatGPT and list comprehensions to a wider range of idioms and technologies for stronger, more general claims:

\textbf{FRQ3} How do different LLMs compare in their success rates and quality scores when applying a variety of Pythonic idioms?

\textbf{FRQ4} What kinds of idiomatic code refactoring types are more beneficial than others?

Answering these would require a large-scale, multi-idiom comparison across GenAI technologies, e.g., ChatGPT, Gemini, and open-source models like Ollama and Deepseek.

\subsection{Human-Centric Evaluations}

Our third research agenda expands human evaluation: this preliminary work relied on only two authors (a researcher and a student), and we would like feedback from a broader set of stakeholders:

\textbf{FRQ5} What is the perceived usefulness and clarity of generated explanations when deciding whether to accept or reject a GenAI-idiomatic refactoring?

\textbf{FRQ6} What is the impact of LLM‑generated refactoring suggestions on developer productivity metrics?

We want to ask developers, students, and experts about their perceived understanding of refactoring, including whether documentation (e.g., a README) matters more than the code itself, and how idiomatic refactoring compares to other refactoring types in a longitudinal study of productivity impact.

\section{Threats to Validity}
\label{sec:threats}

Our key threats to validity stem from this early-results study's intentionally narrow scope: a single technology (ChatGPT, GPT-4o), idiom (list comprehensions), and sample of 15 files, chosen to allow rigorous manual qualitative coding that does not scale to hundreds of files without automation. We view these results as motivating evidence for the larger-scale study we propose, not as a standalone generalizable claim.
Our AST-based detection may create false negatives when added and removed list comprehensions balance out, potentially underestimating ChatGPT’s true accuracy. Critically, our functional-correctness judgments (Section~\ref{4_results}) reflect manual reading and reasoning, not execution or test suites, so they should be read as the annotators' assessment of behavioral equivalence rather than verified, test-based preservation, and could miss subtle semantic differences (e.g., iteration order, exception handling, edge cases) that only surface at runtime. Manual labeling of explanations also involves subjectivity despite cross-validation among authors. The Gunning Fog index is a prose formula not validated for source code, and the sharp drop in comment count removes most of the prose it measures, so we report metric 17 descriptively only. In future work, we plan to verify behavioral equivalence directly via test cases and code execution.
These 15 files are also a small, non-random convenience sample selected from the 900-instance dataset~\cite{zhang2022makingpythoncodeidiomatic} specifically because they targeted list comprehensions and were under 5,400 characters, a filter chosen for compatibility with prompt-based evaluation that may have biased the sample toward shorter, simpler refactoring cases than typical production code. Results may thus not generalize to other idioms, datasets, LLMs, or larger, more complex files.

\section{Conclusion}

Overall, ChatGPT demonstrates strong potential for AI-assisted code refactoring that promotes the use of Pythonic idioms, helping developers align with community conventions. Its syntactically correct transformations and consistent code references could help developers understand refactoring suggestions, but our analysis shows that LLMs are not always aware of the intent behind a refactoring, such as improving program comprehension. Enhancing this abstract reasoning ability, through improved prompt design, fine-tuning, or richer context, could enable future LLMs to better explain suggested changes and help developers understand and adopt idiomatic coding practices.

\section*{Declaration on Generative AI}

 During the preparation of this work, the authors used ChatGPT and Claude in order to: Grammar and spelling check, Paraphrase and reword, Improve writing style, Generate literature review, and Content enhancement. After using these tools, the authors reviewed and edited the content as needed and take full responsibility for the publication's content.

\bibliography{bibliography}

\end{document}